\documentclass[sigconf,screen]{acmart}

\AtBeginDocument{%
  }

\copyrightyear{2027}
\acmYear{2027}
\setcopyright{cc}
\setcctype{by}
\acmConference[KDD '27]{Proceedings of the 33rd ACM SIGKDD Conference on Knowledge Discovery and Data Mining V.1}{August 01--05, 2027}{San Jose, CA, USA}
\acmBooktitle{Proceedings of the 33rd ACM SIGKDD Conference on Knowledge Discovery and Data Mining V.1 (KDD '27), August 01--05, 2027, San Jose, CA, USA}
\acmDOI{10.1145/3862868.3871487}
\acmISBN{979-8-4007-3134-1/2027/08}

\usepackage{amsmath}

\usepackage{amssymb}
\usepackage[skip=2pt]{caption}
\usepackage{graphicx}
\usepackage{subcaption}
\usepackage{multirow}
\usepackage{listings}
\usepackage{makecell}

\definecolor{mygreen}{RGB}{34,150,80}
\definecolor{myred}{RGB}{210,65,65}
\definecolor{myblue}{RGB}{0,90,160}

\begin{document}

\newcommand{\tighttt}[2][8pt]{
  {\fontsize{#1}{#1}\selectfont
   \ttfamily
   \spaceskip=0.3em\relax
   \kern-0.2em#2\kern-0.2em
  }
}

\hypersetup{
    linkcolor=myred,      % \ref, \autoref 等
    citecolor=mygreen,    % \cite
    urlcolor=black       % URL
}

\title{Learning Semantic and Co-engagement Aware Embedding for Item-to-Item Recommendation}

\author{Jingbing Wang}
\affiliation{
  \institution{Meta Inc.}
  \city{Menlo Park}
  \state{CA}
  \country{USA}}
\email{janciswang@meta.com}

\author{Zihan Liu}
\affiliation{
  \institution{Meta Inc.}
  \city{Menlo Park}
  \state{CA}
  \country{USA}}
\email{liuzihan@meta.com}

\author{Yan Yan}
\affiliation{
  \institution{Meta Inc.}
  \city{Menlo Park}
  \state{CA}
  \country{USA}}
\email{chrisyan@meta.com}

\author{Hongwei Wang}
\affiliation{
  \institution{Meta Inc.}
  \city{Menlo Park}
  \state{CA}
  \country{USA}}
\email{hongweiw@meta.com}

\author{Guangtao Wang}
\affiliation{
  \institution{Meta Inc.}
  \city{Menlo Park}
  \state{CA}
  \country{USA}}
\email{guangtaowang@meta.com}

\author{Xia Zhang}
\affiliation{
  \institution{Meta Inc.}
  \city{Bellevue}
  \state{WA}
  \country{USA}}
\email{sharonzhang@meta.com}

\author{Rui Luo}
\affiliation{
  \institution{Meta Inc.}
  \city{Menlo Park}
  \state{CA}
  \country{USA}}
\email{luorui@meta.com}

\author{Yang Gao}
\affiliation{
  \institution{Meta Inc.}
  \city{Menlo Park}
  \state{CA}
  \country{USA}}
\email{alangao@meta.com}

\author{Jiayi He}
\affiliation{
  \institution{Meta Inc.}
  \city{Menlo Park}
  \state{CA}
  \country{USA}}
\email{selenahe@meta.com}

\author{Jianyu Wang}
\affiliation{
  \institution{Meta Inc.}
  \city{Menlo Park}
  \state{CA}
  \country{USA}}
\email{jianyu@meta.com}

\author{Qi Guo}
\affiliation{
  \institution{Meta Inc.}
  \city{Menlo Park}
  \state{CA}
  \country{USA}}
\email{qiguokq@meta.com}

\author{Xiangjun Fan}
\affiliation{
  \institution{Meta Inc.}
  \city{Menlo Park}
  \state{CA}
  \country{USA}}
\email{maxfan@meta.com}

\author{Yuanfeng Li}
\affiliation{
  \institution{Meta Inc.}
  \city{Menlo Park}
  \state{CA}
  \country{USA}}
\email{yuanfengli@meta.com}

\author{Luning Pan}
\affiliation{
  \institution{Meta Inc.}
  \city{Menlo Park}
  \state{CA}
  \country{USA}}
\email{luningp@meta.com}

\author{Zhenheng Yang}
\affiliation{
  \institution{Meta Inc.}
  \city{Menlo Park}
  \state{CA}
  \country{USA}}
\email{zhenheny@meta.com}

\author{Xuan Zou}
\affiliation{
  \institution{Meta Inc.}
  \city{Bellevue}
  \state{WA}
  \country{USA}}
\email{kelvinzou@meta.com}

\author{Mingze Gao}
\affiliation{
  \institution{Meta Inc.}
  \city{Menlo Park}
  \state{CA}
  \country{USA}}
\email{gaomingze@meta.com}

\author{Hongyu Xiong}
\authornote{Corresponding author.}
\affiliation{
  \institution{Meta Inc.}
  \city{Menlo Park}
  \state{CA}
  \country{USA}}
\email{richardxiong@meta.com}

\author{Zhengyu Su}
\affiliation{
  \institution{Meta Inc.}
  \city{New York}
  \state{NY}
  \country{USA}}
\email{zhengyu@meta.com}

\renewcommand{\shortauthors}{Jingbing Wang et al.}

\begin{abstract}
    \textit{Item-to-item (I2I) recommendation} retrieves and recommends items related to those a user has previously engaged with.
    Its effectiveness depends on item embeddings.
    Beyond capturing the \textit{semantic content} of an item, a high-quality embedding should also encode the \textit{collaborative signals} reflected in user behavior.
    Specifically, it should place two items close when they are likely to attract similar engagement, even if their content is not similar.
    
    To this end, we propose an I2I embedding model built on a \textit{multimodal large language model (MLLM)} and trained under a \textit{multi-task learning} framework with two complementary objectives.
    The \textit{primary} task is an in-batch \textit{contrastive learning} module that learns item representations from carefully curated positive item pairs.
    The \textit{auxiliary} task asks the model to reason over a pair of items, jointly considering their semantic relationship and other signals, and to predict whether the pair is likely to exhibit strong co-engagement.
    This reasoning task encourages the base MLLM to internalize both item semantics and user engagement structure, yielding more generalizable item embeddings.
    We further study two implementations of the auxiliary task.
    The first \textit{distills} behavioral reasoning from a larger teacher MLLM, while the second uses \textit{reinforcement learning} to align the base MLLM with real co-engagement patterns.
    
    Extensive offline and online experiments on our short video platform show that our model substantially outperforms strong multimodal baselines, especially on cold-start content.
    The live A/B test increases watch time by $31.5\%$ on the I2I retrieval traffic and $3.6\%$ overall.

\end{abstract}

\begin{CCSXML}
<ccs2012>
   <concept>
       <concept_id>10010147.10010178.10010179</concept_id>
       <concept_desc>Computing methodologies~Natural language processing</concept_desc>
       <concept_significance>500</concept_significance>
       </concept>
   <concept>
       <concept_id>10010147.10010178.10010224</concept_id>
       <concept_desc>Computing methodologies~Computer vision</concept_desc>
       <concept_significance>500</concept_significance>
       </concept>
   <concept>
       <concept_id>10002951.10003227.10003351</concept_id>
       <concept_desc>Information systems~Data mining</concept_desc>
       <concept_significance>500</concept_significance>
       </concept>
 </ccs2012>
\end{CCSXML}

\ccsdesc[500]{Computing methodologies~Natural language processing}
\ccsdesc[500]{Computing methodologies~Computer vision}
\ccsdesc[500]{Information systems~Data mining}

\keywords{Item-to-item recommendation; Short-video recommendation; Multimodal large language models; Contrastive learning; Multi-task learning; Co-engagement behavior reasoning}

\maketitle

\section{Introduction}
    \textit{Item-to-item (I2I) recommendation} \cite{sarwar2001item,zhang2009optimized,barkan2016item2vec,ying2018graph,wang2018billion,yang2020large} retrieves candidate items by first selecting a set of seed items from a user's recent interaction history and then retrieving items that are similar to those seeds.
    Owing to its lightweight serving architecture and ability to rapidly adapt to evolving user interests, I2I retrieval has become one of the primary candidate generation strategies in the industry \cite{zhang2025notellm,zhao2026uninote}.

    Modern I2I retrieval is predominantly implemented using an embedding-based retrieval framework.
    Each item is mapped into a dense embedding space, and \textit{approximate nearest neighbor (ANN)} search \cite{douze2025faiss,guo2020accelerating} is used to efficiently retrieve similar items from billions of candidates.
    Consequently, the quality of the learned item embeddings is important to the retrieval performance.
    An effective embedding should capture not only \textit{semantic similarity} between items but also \textit{collaborative signals} reflected in user behavior.
    Specifically, semantically similar items should naturally be close in the embedding space;
    more importantly, items that consistently attract similar users should also have similar embeddings, even if their semantic content differs.
    
\begin{figure}[t]
        \begin{subfigure}{0.45\textwidth}
            \centering
            \includegraphics[width=\linewidth]{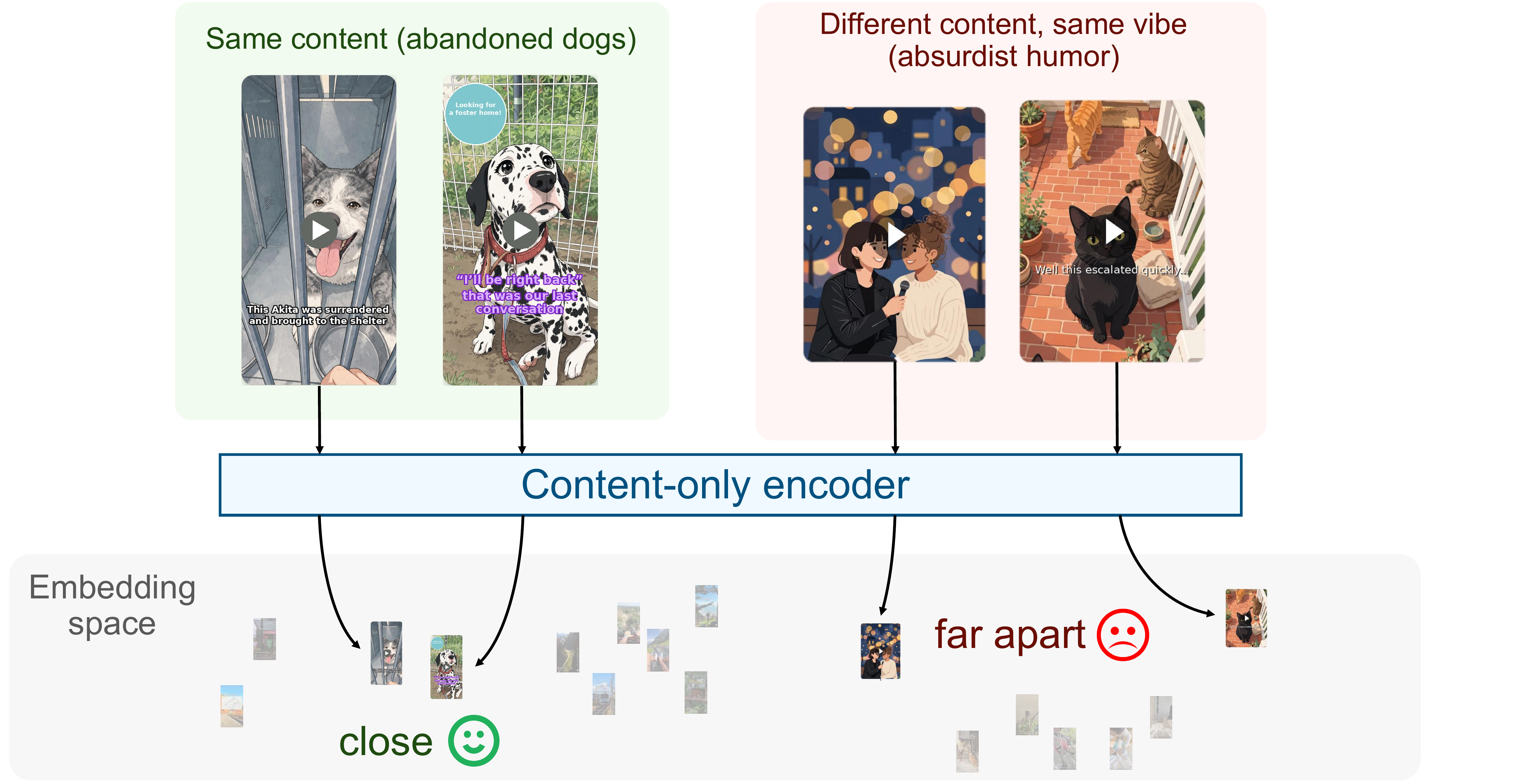}
            \caption{Content-only encoder}
            \label{fig:example1}
        \end{subfigure}
        \vspace{1em}
        \vfill
        \begin{subfigure}{0.45\textwidth}
            \centering
            \includegraphics[width=\linewidth]{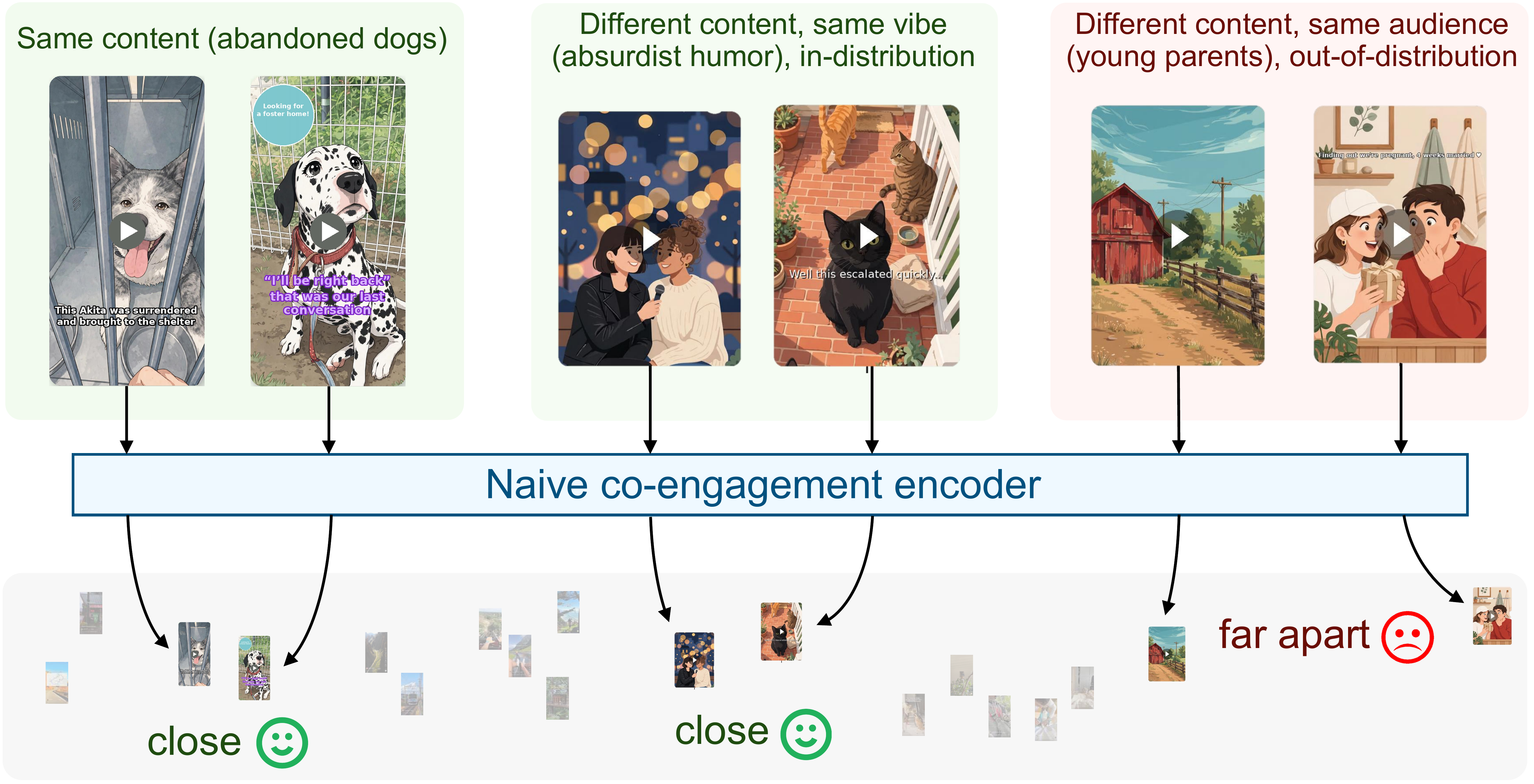}
            \caption{Naive co-engagement encoder}
            \label{fig:example2}
        \end{subfigure}
        \vspace{1em}
        \vfill
        \begin{subfigure}{0.45\textwidth}
            \centering
            \includegraphics[width=\linewidth]{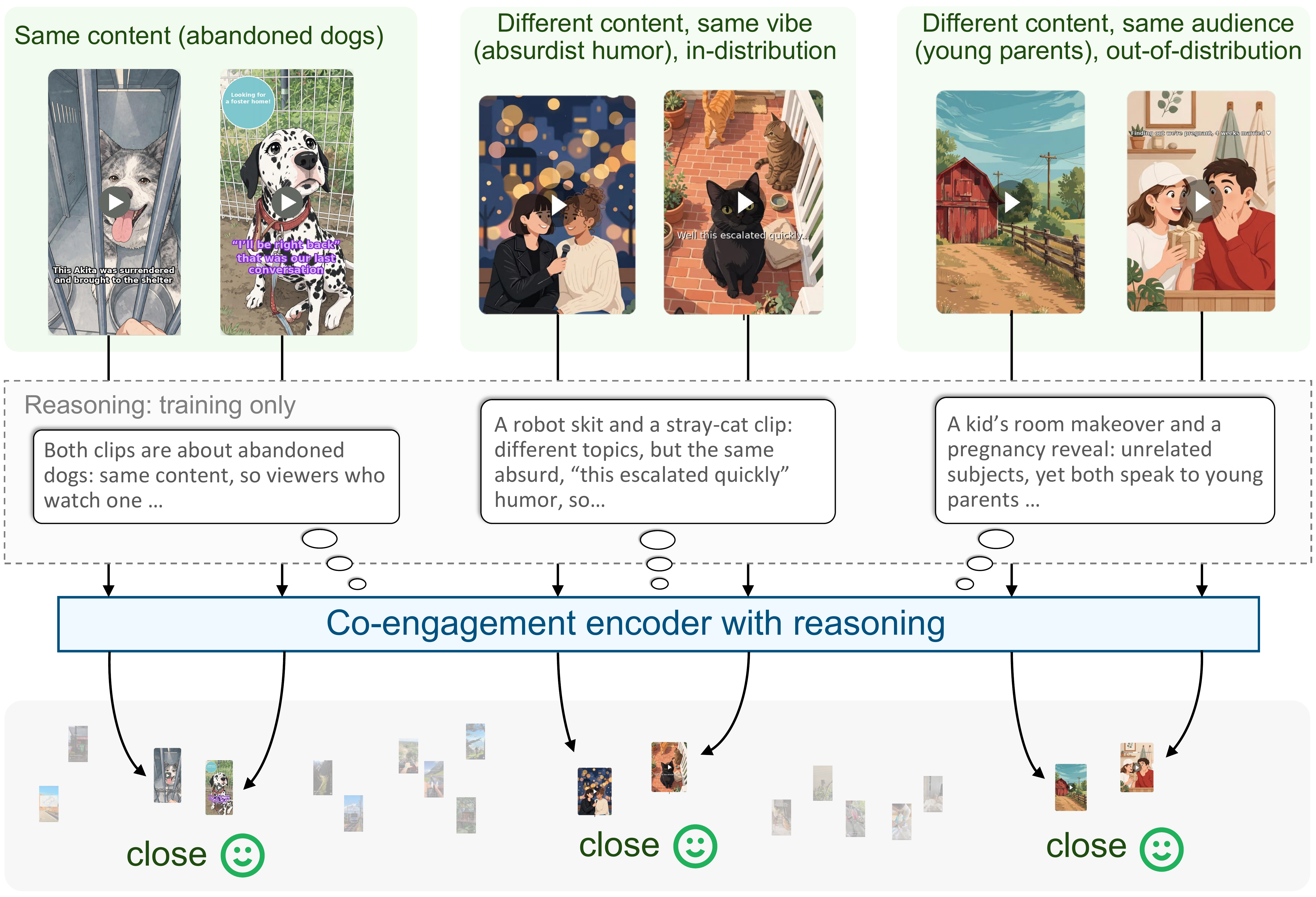}
            \caption{Co-engagement encoder with reasoning (ours)}
            \label{fig:example3}
        \end{subfigure}
        \caption{Reasoning helps I2I embeddings generalize. I2I recommendation retrieves nearest neighbors in an embedding space, so embeddings must capture co-engagement, not just content. (a) A content-only encoder misses co-engaged videos with different content. (b) Naive co-engagement training fails on out-of-distribution pairs. (c) Ours reasons about why videos co-engage during training only, relating even out-of-distribution pairs.}
        \label{fig:example}
        \vspace{-1ex}
    \end{figure}

    Existing methods typically combine semantic supervision with co-engagement signals to optimize both objectives jointly \cite{zheng2024adapting,wang2024secor,yao2025saviorrec}.
    However, the challenge is not merely balancing two competing objectives.
    Co-engagement is itself a latent property that cannot be directly inferred from content similarity alone.
    Whether two videos are likely to be consumed by the same users often depends on complex factors such as creator identity, audience preference, presentation style, social trends, and other contextual signals.
    These latent factors jointly determine collaborative user behavior but are rarely explicitly modeled by existing embedding methods.
    As illustrated in Figure \ref{fig:example}, conventional embedding learning is supervised only by co-engagement labels indicating whether two videos should be close in the embedding space.
    While this encourages the model to fit the observed behavioral similarity, it provides no supervision regarding the underlying reasons \textit{why} the two videos attract similar user engagement.
    Consequently, the model tends to memorize correlations in the training data rather than learning the latent factors that govern collaborative behavior.
    As a result, when encountering item pairs outside the training distribution, it often relies primarily on semantic similarity, leading to poor generalization.

    Our insight is that improving embedding generalization requires modeling the latent factors leading to collaborative behavior, rather than simply fitting co-engagement labels.
    Fortunately, recent \textit{multimodal large language models (MLLMs)} \cite{alayrac2022flamingo,liu2023visual,bai2025qwen3,li2026qwen3} possess strong reasoning capabilities over heterogeneous information, making them well suited for this purpose.
    They can jointly analyze multimodal content, metadata, and contextual cues, and reason about why two items are likely to appeal to the same user.

    Motivated by this observation, we propose \textbf{SCENE} (\textbf{S}emantic and \textbf{C}o-\textbf{EN}gagement aware \textbf{E}mbedding), a \textit{multi-task learning} framework built on a shared MLLM backbone.
    The backbone simultaneously supports both embedding generation and natural language reasoning.
    (1) The \textit{primary} task is a standard \textit{contrastive learning} objective, where carefully curated positive item pairs are optimized using in-batch contrastive learning to learn high-quality embeddings.
    (2) To enable the backbone to model collaborative behavior explicitly, we introduce an \textit{auxiliary} reasoning task.
    Given a pair of items, the model is required to analyze the available multimodal information, infer the latent factors that influence user behavior, and predict whether the pair is likely to exhibit high co-engagement.
    Unlike conventional embedding learning which only optimizes the final similarity objective, the auxiliary task encourages the model to explicitly reason about the causes of collaborative behavior.
    Consequently, the acquired behavioral knowledge is injected into the shared backbone, resulting in embeddings with stronger generalization ability.
    Importantly, the auxiliary reasoning task is used only in training.
    The reasoning capability is internalized into the backbone parameters, while inference requires only a single forward pass to generate embeddings.
    Therefore, our framework introduces no additional computational overhead during serving.

    We explore two approaches for constructing the auxiliary reasoning task.
    (1) The first is \textit{knowledge distillation}.
    We employ a larger teacher MLLM to reason about the behavioral relationship between two items and generate reasoning traces explaining their co-engagement patterns.
    After quality filtering, these reasoning traces are used to train the backbone model through supervised fine-tuning.
    (2) The second approach uses \textit{reinforcement learning (RL)}.
    Since ground-truth co-engagement labels are directly available from user interaction logs, we optimize the backbone using \textit{Group Relative Policy Optimization (GRPO)} \cite{shao2024deepseekmath}, where the model explores different reasoning trajectories and receives rewards based on the correctness of its co-engagement prediction.
    This allows the reasoning process to align with real collaborative user behavior, enabling the model to internalize the latent mechanisms that govern co-engagement.

    Extensive offline experiments show that SCENE outperforms strong multimodal baselines across all three evaluation sets.
    The ablation study demonstrates the effectiveness of the reasoning module as well as the reinforcement learning approach.
    In an online A/B test, SCENE improves watch time by $31.5\%$ on the I2I retrieval traffic and $3.6\%$ overall.

\section{Related Work}
    \subsection{Item-to-Item Recommendation}
        I2I retrieval is a widely adopted paradigm in large-scale recommendation.
        Early methods rely on collaborative filtering: ItemCF \cite{sarwar2001item,zhang2009optimized} estimates item similarity from user co-occurrence and retrieves nearest neighbors.
        Representation learning then shifted the field to embedding-based retrieval: Item2Vec \cite{barkan2016item2vec} learns item embeddings by treating interaction sequences like word sequences, and graph-based systems such as PinSage \cite{ying2018graph}, billion-scale commodity embeddings \cite{wang2018billion}, and large-scale product graphs \cite{yang2020large} further improve embedding quality in production.
        We also follow the embedding-based paradigm, but whereas these methods optimize embeddings purely from collaborative signals such as co-occurrence or graph connectivity, we add a reasoning task that models the latent behavioral factors behind co-engagement, helping the embeddings generalize beyond observed interactions.

    \subsection{Multimodal Large Language Models}
        MLLMs have advanced multimodal representation learning.
        Rather than training task-specific dual encoders, recent work uses their semantic understanding to produce universal embeddings, e.g., VLM2Vec \cite{jiang2024vlm2vec}, E5-V \cite{jiang2024e5}, MM-Embed \cite{lin2025mm}, RZenEmbed \cite{jian2025rzenembed}, and the Qwen3-VL embedding models \cite{bai2025qwen3,li2026qwen3}.
        These embedding can be used in a variety of downstream domains including content understanding, content moderation, search, and recommendation \cite{zhang2025notellm,yao2025saviorrec,wang2025reasoning,yu2026rules,liu2026ips,zhao2026uninote}.
        For recommendation specifically, NoteLLM-2 \cite{zhang2025notellm} and UniNote \cite{zhao2026uninote} build multimodal embedding models for representation and ranking, and SaviorRec \cite{yao2025saviorrec} aligns semantic representations with behavioral supervision for cold start.
        Our work is complementary: instead of a new architecture, we study how reasoning supervision improves the representation learning itself, and can adopt modern backbones such as Qwen3-VL while strengthening their ability to capture collaborative signals.

    \subsection{Reasoning for Recommendation and Representation Learning}
        Reasoning has recently become an effective mechanism for improving LLMs.
        In recommendation, RecMind \cite{wang2024recmind} uses reinforcement learning to enhance recommendation reasoning, while Rec-R1 \cite{lin2025rec} and ThinkRec \cite{yu2026thinkrec} show that chain-of-thought improves quality by modeling intermediate decisions.
        For representation learning, Think-Then-Embed \cite{cui2025think} generates intermediate reasoning before embedding extraction, providing richer supervision than directly optimizing a similarity objective.
        We build on this idea but differ in three ways: (1) our reasoning targets collaborative behavior rather than generic semantics, requiring the model to explain why two videos attract the same users and predict their co-engagement; (2) reasoning is an auxiliary task jointly optimized with contrastive embedding learning; and (3) we study both supervised distillation and reinforcement learning from real user interaction signals, aligning the reasoning with observed collaborative behavior.

\begin{figure*}[t]
    \centering
    \includegraphics[width=0.95\textwidth]{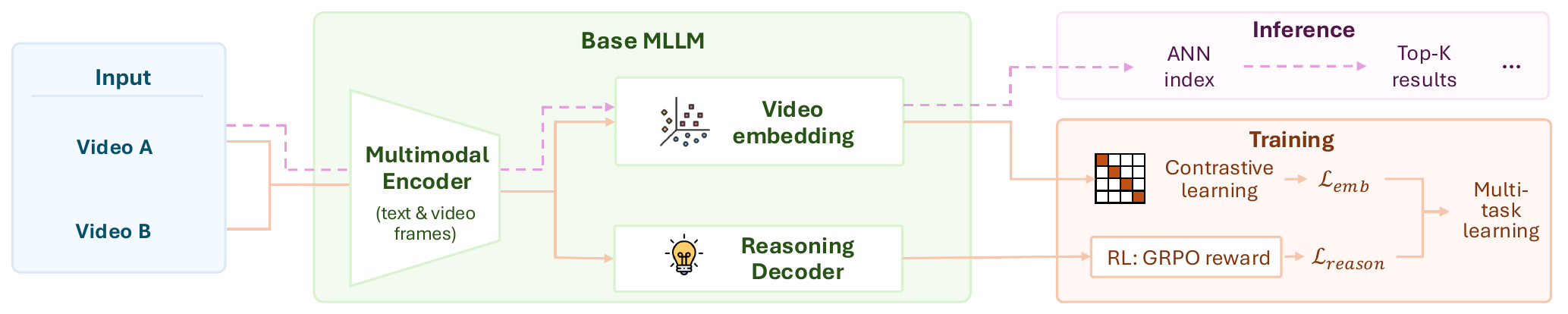}
    \caption{Overview of the proposed framework. The primary task learns retrieval-oriented video embeddings via in-batch contrastive learning on historical co-engagement pairs, while the auxiliary task teaches the base MLLM to reason about the latent behavioral factors underlying collaborative user engagement through either knowledge distillation or reinforcement learning. At inference time, only the embedding encoder is used for ANN retrieval, introducing no additional online latency.}
    \label{fig:framework}
    \vspace{-1ex}
\end{figure*}

\section{Our Approach}
    \subsection{The Multi-task Learning Framework}
    \label{sec:framework}
        The proposed framework is illustrated in Figure \ref{fig:framework}.
        Given two videos $v_i, v_j$, let $r(v_i,v_j)$ denote their collaborative relevance, which reflects the likelihood that the two videos are consumed by similar users.
        The objective of I2I retrieval is to estimate the collaborative relevance between videos.
        However, directly modeling the pairwise relevance function is computationally infeasible at industrial scale. Therefore, modern I2I retrieval systems adopt a \textit{factorized embedding} formulation, where each video is independently encoded by an embedding function $f_{\theta}(\cdot)$ and the relevance is approximated by
        \begin{equation}
            r(v_i,v_j) \approx s \big( f_{\theta}(v_i), f_{\theta}(v_j) \big) + \epsilon(v_i,v_j),
        \end{equation}
        where $s(\cdot,\cdot)$ denotes cosine similarity.
        The first term corresponds to the embedding-based estimation of collaborative relevance, while $\epsilon(v_i,v_j)$ conceptually represents the \textit{residual factors} that cannot be fully captured by independently generated embeddings.
        These factors may include pair-dependent behavioral patterns such as creator affinity, audience overlap, presentation style, and contextual trends.
        %We emphasize that $\epsilon(v_i,v_j)$ is introduced only as an intuitive illustration of the approximation limitation of embedding factorization, rather than a rigorous quantitative decomposition.

        \subsubsection{Primary Task}
        In our multi-task learning framework, the embedding objective serves as the primary task, which aims to learn an encoder $f_\theta(\cdot)$ that accurately estimates collaborative relevance through embedding similarity:
        \begin{equation}
            \theta_{\mathrm{emb}} = \arg\min_{\theta} \mathbb{E}_{(v_i,v_j)} \Big[ \mathcal{L}_{\mathrm{emb}} \Big( r(v_i,v_j), s \big( f_{\theta}(v_i), f_{\theta}(v_j) \big) \Big) \Big].
        \end{equation}
        
        Although the primary task directly optimizes the retrieval objective, accurately learning the embedding similarity term alone is challenging because the residual factors $\epsilon(v_i,v_j)$ are not explicitly modeled.
        The model only observes the final collaborative signal and receives limited supervision about the latent behavioral factors that determine why two videos attract similar users.

        \subsubsection{Auxiliary Task}
        To address this limitation, we introduce an auxiliary reasoning task based on a shared MLLM backbone.
        Given a pair of videos, the reasoning task requires the model to analyze multimodal content, metadata, and contextual information, and infer the latent factors contributing to their collaborative relevance.
        The goal of the auxiliary task is not to directly predict $\epsilon(v_i,v_j)$, since doing so would require explicitly modeling pairwise interactions between the two videos, which is incompatible with the factorized embedding formulation.
        Instead, the reasoning task provides complementary supervision that helps the shared backbone learn embeddings containing these latent behavioral factors.
        
        \vspace{0.8em}
        Through joint optimization of the primary embedding task and the auxiliary reasoning task, the auxiliary supervision updates the shared parameters $\theta$, resulting in an improved embedding function:
        \begin{equation}
            \theta_{\mathrm{mtl}} = \arg\min_{\theta} \big( \mathcal{L}_{\mathrm{emb}} + \lambda \mathcal{L}_{\mathrm{reason}} \big),
        \end{equation}
        where $\lambda$ controls the contribution of the auxiliary reasoning task.
        
        By incorporating reasoning supervision, the learned encoder can better capture the latent factors underlying collaborative behavior. Consequently, the embedding similarity produced by the multi-task model provides a more accurate estimation of the collaborative relevance:
        \begin{equation}
            r(v_i,v_j)
            \approx
            s\!\left(
            f_{\theta_{\mathrm{mtl}}}(v_i),
            f_{\theta_{\mathrm{mtl}}}(v_j)
            \right)
            +
            \epsilon_{\mathrm{mtl}}(v_i,v_j),
        \end{equation}
        where the residual term $\epsilon_{\mathrm{mtl}}$ is expected to be \textit{smaller} than that of the embedding-only model due to the enriched behavioral representations learned from the auxiliary task.
        
        During inference, only the embedding branch is retained for ANN retrieval. The reasoning task is used only during training to improve the shared encoder and introduces no additional computational overhead or serving latency.

    \subsection{Contrastive Learning on Item Embeddings}
    \label{sec:contrastive}
        The primary task learns item embeddings through contrastive learning.
        Since the underlying collaborative relevance $r(v_i,v_j)$ is not directly observable, we approximate it using historical user co-engagement and construct positive training pairs accordingly.
        The base MLLM is then optimized to produce embeddings that capture the observed collaborative signals.

        \subsubsection{Data Collection}
            We construct positive training pairs from historical user engagement logs collected within a predefined time window.
            For each video $v$, we first compute the set of unique users who engaged with the video, denoted by $U(v)$, together with several metadata attributes including the author identity, language, and media age.
            An engagement is defined as any of the following user actions: \textit{share}, \textit{click profile}, \textit{comment}, \textit{save}, or \textit{like}.
            
            Candidate video pairs are then generated by performing a self-join on each user's engagement history, where any two videos engaged by the same user form a candidate pair.
            To improve data quality, we retain only pairs that satisfy three criteria: (1) the two videos have the same language; (2) they are created by different authors; and (3) they share at least five common engaged users.
            
            For each candidate pair $(v_i,v_j)$, let $u_i=|U(v_i)|$, $u_j=|U(v_j)|$, $u_{ij}=|U(v_i)\cap U(v_j)|$, and $N$ denote the total number of engaged users in the collection. We first compute the \textit{normalized pointwise mutual information (NPMI)}:
            \begin{equation}
                \mathrm{NPMI}(v_i,v_j)=\frac{\ln\left(\frac{u_{ij}N}{u_i u_j}\right)}{-\ln\left(\frac{u_{ij}}{N}\right)},
            \end{equation}
            which removes the popularity bias of highly engaged videos and produces a score in the range $[-1,1]$.
            To improve the robustness of low-frequency pairs, we further apply a \textit{reliability shrinkage factor}:
            \begin{equation}
            \mathrm{Rel}(v_i,v_j)=\frac{u_{ij}}{u_{ij}+30}.
            \end{equation}
    
            The final collaborative relevance score, the \textit{shrinkage-adjusted NPMI} (SPMI), is defined as
            \begin{equation}
            \mathrm{SPMI}(v_i,v_j)=\mathrm{NPMI}(v_i,v_j)\times\mathrm{Rel}(v_i,v_j).
            \end{equation}
            
            Finally, video pairs are partitioned into training and evaluation sets according to a hash of the video identifiers. Only pairs whose SPMI score exceeds a predefined threshold are retained, and positive training pairs are randomly sampled from the resulting training split during optimization.

        \subsubsection{Video Embedding}
        Given a video, we uniformly sample a fixed number of frames and feed them into the base MLLM.
        We use the final token representation from the last hidden layer of the MLLM as the video embedding, since the final token representation aggregates information from the entire multimodal input sequence.
        The resulting video embedding is optimized by the primary contrastive objective and shares the same backbone parameters with the auxiliary reasoning task.

        \subsubsection{In-batch Contrastive Learning}
        Given a mini-batch containing $N$ positive video pairs $\{(v_i,v_i^+)\}_{i=1}^{N}$, the base MLLM encodes each video into embeddings $\mathbf{z}_i$ and $\mathbf{z}_i^+$.
        For each anchor video, its paired video serves as the positive sample, while the remaining videos in the mini-batch are treated as negative samples.
        The similarity function $s(\mathbf{z}_i,\mathbf{z}_j)$ is computed using cosine similarity.
        Following CLIP \cite{radford2021learning}, we adopt a symmetric in-batch contrastive objective.
        The loss from the first video to its paired video is
        \begin{equation}
            \mathcal{L}_{v\rightarrow v^+}=-\frac{1}{N}\sum_{i=1}^{N}\log\frac{\exp \big( s(\mathbf{z}_i,\mathbf{z}_i^+)/\gamma \big)}{\sum_{k=1}^{N}\exp \big( s(\mathbf{z}_i,\mathbf{z}_k^+)/\gamma \big)},
        \end{equation}
        where $\gamma$ denotes the temperature parameter.
        Similarly, the reverse direction is defined as
        \begin{equation}
            \mathcal{L}_{v^+\rightarrow v}=-\frac{1}{N}\sum_{i=1}^{N}\log\frac{\exp \big( s(\mathbf{z}_i^+,\mathbf{z}_i)/\gamma \big)}{\sum_{k=1}^{N}\exp \big(s(\mathbf{z}_i^+,\mathbf{z}_k)/\gamma \big)}.
        \end{equation}
        
        The symmetric contrastive loss is then defined as
        \begin{equation}
            \mathcal{L}_{\mathrm{ctr}}=\frac{1}{2}\left(\mathcal{L}_{v\rightarrow v^+}+\mathcal{L}_{v^+\rightarrow v}\right).
        \end{equation}

        \subsubsection{Matryoshka Representation Learning}
        To support different latency and memory requirements during online retrieval, we further adopt \textit{matryoshka representation learning (MRL)} \cite{kusupati2022matryoshka}.
        Instead of optimizing only the full-dimensional embedding, MRL jointly optimizes multiple nested embedding prefixes with different dimensionalities.
        Let $\mathcal{D}=\{d_1,d_2,\ldots,d_K\}$ denote the set of embedding dimensions.
        For each $d_k\in\mathcal{D}$, we compute the symmetric contrastive loss $\mathcal{L}_{\mathrm{ctr}}^{(d_k)}$ using the first $d_k$ dimensions of the embedding. The final embedding objective is defined as
        \begin{equation}
            \mathcal{L}_{\mathrm{emb}}=\frac{1}{K}\sum_{k=1}^{K}\mathcal{L}_{\mathrm{ctr}}^{(d_k)}.
        \end{equation}
        
        By jointly optimizing multiple embedding dimensions, a single trained model can generate embeddings of different dimensionalities during inference, enabling flexible trade-offs between retrieval accuracy, memory consumption, and serving latency without retraining.

    \subsection{Reasoning over Co-engagement Pattern}
        While the primary task learns retrieval-oriented embeddings from historical co-engagement signals, it provides supervision only on \emph{whether} two videos should be close in the embedding space.
        As discussed in Section \ref{sec:framework}, this supervision does not explicitly reveal the latent behavioral factors that drive collaborative user engagement.
        To bridge this gap, we introduce an auxiliary reasoning task that is jointly optimized with the embedding objective.
        
        Given a pair of videos $(v_i,v_j)$, the model is asked to analyze their multimodal content and explain \textit{why} the two videos are (or are not) likely to attract the same users.
        Unlike conventional binary classification, the model is required to explicitly generate the reasoning process before producing the final judgment.
        Specifically, the generated response consists of four components: (1) a factual description of video $v_i$, (2) a factual description of video $v_j$, (3) an explanation of their behavioral relationship, and (4) a final co-engagement prediction.
        
        The reasoning task shares the same base model as the embedding encoder.
        During training, the base model receives both the embedding supervision from the primary task and the reasoning supervision from the auxiliary task.
        Consequently, the behavioral knowledge learned through reasoning is distilled into the shared model parameters, enabling the embedding encoder to better capture the latent factors governing co-engagement relevance.
        Since the reasoning branch is only used during training, online inference remains identical to the standard embedding-based retrieval pipeline.
        
        Formally, given a video pair $x=(v_i,v_j)$ and the target reasoning sequence
        $\mathbf{y}=(y_1,\ldots,y_T)$, the reasoning objective is the standard autoregressive language modeling loss
        \begin{equation}
        \label{eq:reason_loss}
            \mathcal{L}_{\mathrm{reason}} = -\sum_{t=1}^{T} \log p_{\theta}(y_t\mid x,y_{<t}).
        \end{equation}
        
        We investigate two complementary approaches for constructing the reasoning supervision: supervised \textit{knowledge distillation} from a stronger teacher model and \textit{reinforcement learning} directly optimized using co-engagement feedback.

        \subsubsection{Knowledge Distillation}
        The first approach constructs reasoning supervision through knowledge distillation.
        We employ a stronger multimodal teacher model to analyze each video pair and generate a natural-language explanation describing the behavioral relationship between the two videos.
        Rather than merely predicting whether two videos are co-engaged, the teacher is instructed to first understand the content of each video, identify the latent factors that may influence user behavior, and finally explain why the two videos are likely to share the same audience or appeal to different audiences.
        The instruction prompt for the teacher is provided in Appendix \ref{app:prompt_teacher}.
        
        The generated reasoning traces serve as supervision for a smaller student MLLM with the same architecture as the embedding backbone.
        The student is optimized using the autoregressive objective in Eq. (\ref{eq:reason_loss}), allowing it to internalize the behavioral knowledge contained in the teacher-generated reasoning process.
        The prompt for training the student MLLM is provided in Appendix \ref{app:prompt_sft}.

        \subsubsection{Reinforcement Learning}
        Although teacher-generated reasoning provides high-quality supervision, it is ultimately limited by the teacher model itself.
        To further align the reasoning process with real user behavior, we additionally optimize the model using reinforcement learning with historical co-engagement signals as direct feedback.
        
        Starting from the distilled reasoning model, the model generates both the reasoning trajectory and the final co-engagement prediction for each video pair.
        We optimize the model using \textit{Group Relative Policy Optimization (GRPO)} \cite{shao2024deepseekmath}, where multiple responses are sampled for the same input and optimized according to their relative rewards within the group.
        
        The primary reward is based on the final co-engagement prediction.
        Specifically, the model is required to output a structured conclusion indicating whether the two videos are likely to be co-engaged.
        The prediction is extracted from the generated conclusion and compared with the ground-truth label.
        A positive reward is assigned to the model when the prediction matches the observed co-engagement label.
        
        However, optimizing only the final prediction reward may lead to degenerate reasoning behaviors, where the model learns to exploit the binary reward without generating meaningful explanations.
        Therefore, we additionally introduce auxiliary rewards to encourage high-quality reasoning generation.
        These rewards consider factors including output format consistency and reasoning completeness.
        The overall reward is computed by combining the correctness reward with these auxiliary constraints.
        
        Compared with supervised distillation, reinforcement learning allows the model to directly optimize toward real collaborative user behavior rather than imitate a fixed teacher model, enabling it to discover reasoning patterns that better explain co-engagement relationships.
        The comparison between distillation and RL is provided in ablation study (Section \ref{sec:ablation}) and case study (Section \ref{sec:case_study}).

        \begin{table*}[t]
            \centering
            \small
            \setlength{\tabcolsep}{8pt}
            \renewcommand{\arraystretch}{1.1}
            \begin{tabular}{lccccccc}
                \toprule
                 \multirow{2}{*}{\textbf{Methods}} & \multicolumn{3}{c}{\textbf{In-distribution Eval Set}} & \multicolumn{2}{c}{\textbf{Binary Classification Eval Set}} & \multicolumn{2}{c}{\textbf{Online Simulation Eval Set}} \\
                \cmidrule(lr){2-4} \cmidrule(lr){5-6} \cmidrule(lr){7-8}
                & \textit{InfoNCE Loss} $\downarrow$ & \textit{Hit@1} $\uparrow$ & \textit{Hit@50} $\uparrow$ & \textit{ROC-AUC} $\uparrow$ & \textit{F1} $\uparrow$ & \textit{R@P70} $\uparrow$ & \textit{R@P80} $\uparrow$ \\
                \midrule
                SCENE-RL & $\bf{7.343}$ & $\bf{0.198}$ & $\bf{0.855}$ & $\bf{0.881}$ & $\bf{0.504}$ & $\bf{0.075}$ & $\bf{0.037}$ \\
                U2I Item Tower & $7.396$ & $0.162$ & $0.684$ & $0.786$ & $0.417$ & $0.010$ & $0.005$ \\
                Qwen3-VL-8B & $7.530$ & $0.018$ & $0.153$ & $0.612$ & $0.217$ & - & - \\
                Qwen3-VL-Embedding-2B & $7.485$ & $0.049$ & $0.271$ & $0.714$ & $0.319$ & $0.042$ & $0.015$ \\
                \midrule
                SCENE-CL-only & $7.361$ & $0.181$ & $0.818$ & $0.858$ & $0.449$ & $0.045$ & $0.032$ \\
                SCENE-distillation & $7.354$ & $0.189$ & $0.826$ & $0.860$ & $0.459$ & $0.069$ & $0.036$ \\
                SCENE-RL-label-only & $7.355$ & $0.184$ & $0.822$ & $0.860$ & $0.461$ & $0.049$ & $0.034$ \\
                SCENE-RL-semantic-only & $7.358$ & $0.187$ & $0.828$ & $0.864$ & $0.463$ & $0.055$ & $0.034$ \\
                \bottomrule
            \end{tabular}
            \vspace{1ex}
            \caption{Offline evaluation results on the three evaluation sets. The best value in each column is shown in bold. Qwen3-VL-8B fails to achieve the precision thresholds required for R@P70 and R@P80 on the Online Simulation Eval Set, and therefore the corresponding metrics are omitted.}
            \label{tab:offline}
            \vspace{-1ex}
        \end{table*}

\section{Online Serving}
    We evaluate the proposed embedding model as an online embedding service to support cold-start recommendation in the recommendation system.
    The service is built on our trained SCENE model and runs on a GPU inference cluster based on vLLM \cite{kwon2023efficient}.
    To efficiently process raw videos, we adopt \texttt{torchcodec} for video decoding and frame extraction.
    
    When a newly uploaded video is assigned a unique video identifier, an asynchronous processing pipeline automatically dispatches the video to the embedding service.
    The service uniformly samples four frames from the video using \texttt{torchcodec} and feeds them, together with the associated textual metadata, into the embedding model.
    The hidden representation of the last token from the final transformer layer is extracted as the video representation and truncated to a $128$-dimensional embedding.
    The generated embedding is then written into the feature store, where it becomes immediately available to downstream recommendation components.
    
    The online retrieval system directly consumes the generated embeddings for ANN retrieval during candidate generation, enabling newly uploaded videos to participate in recommendation shortly after creation.
    Besides real-time inference for newly uploaded videos, the same pipeline also supports large-scale offline backfilling for existing videos by processing video identifiers in batch.
    Our SCENE model runs on a cluster of $240$ NVIDIA A100 GPUs, providing sufficient throughput to support both real-time embedding generation and offline backfill.

\section{Experiment}
    \subsection{Datasets}
        We construct the training dataset from one month of historical short video engagement logs.
        For each user, we retain at most the most recent $200$ engaged videos.
        This results in approximately $193$ billion user-video engagement records, covering $2.4$ billion unique users and $3.6$ billion unique videos.
        
        Positive training pairs are constructed by performing a self-join over each user's engagement history. Two videos form a candidate pair if they are engaged by the same user.
        Following the procedure described in Section \ref{sec:contrastive}, we retain only pairs that satisfy the language, author, and minimum co-engagement constraints, and compute their collaborative relevance using the proposed SPMI score.
        Pairs with SPMI greater than $0.05$ are used as positive training pairs, resulting in approximately $6$ billion video pairs.
        
        To comprehensively evaluate retrieval performance, we construct three evaluation datasets.
        \textbf{In-distribution evaluation set} is a clean holdout set sampled from the same pair construction pipeline using a disjoint hash partition and contains only positive pairs.
        It is primarily used to monitor training convergence and evaluate retrieval quality on \textit{in-distribution} data.
        \textbf{Binary classification evaluation set} is a binary classification set containing both positive pairs and popularity-matched hard negatives, with a positive-to-negative ratio of $1:9.5$.
        Negative pairs are constructed by matching videos with similar popularity, language, and different authors while ensuring that no historical co-engagement exists, preventing the model from exploiting popularity as a shortcut.
        \textbf{Online simulation evaluation set} is designed to simulate the online retrieval scenario.
        It is constructed from user interactions collected after the training period and focuses on retrieving newly uploaded cold-start videos from hot seed videos, thereby evaluating the model's \textit{generalization} to future unseen data.

    \subsection{Evaluation Metrics}
        On the in-distribution eval set, we measure how well the embeddings retrieve related videos.
        The metrics are computed \emph{in-batch}: within each evaluation batch, every query video is ranked by cosine similarity against the other videos in the same batch, with its paired video as the single ground-truth positive.
        We report \textbf{Hit@1} and \textbf{Hit@50} averaged over batches.
        We additionally report the \textbf{InfoNCE loss} on this set, which is likewise computed in-batch and reflects how well the contrastive objective separates each positive from the in-batch negatives (lower is better).

        On the binary classification eval set, we assess whether the model can distinguish co-engaged from non-co-engaged video pairs.
        We report \textbf{ROC-AUC} and and \textbf{F1}.

        On the online simulation eval set, which approximates the real retrieval setting, we report recall at a fixed precision, \textbf{R@P70} and \textbf{R@P80} (recall when precision is held at $70\%$ and $80\%$), reflecting the high-precision regime required for online serving.

        \begin{table*}[t]
            \centering
            \small
            \setlength{\tabcolsep}{3pt}
            \renewcommand{\arraystretch}{1.1}
            \begin{tabular}{ccccccccccccc}
                \toprule
                \multirow{2}{*}{\textbf{Date}} & \multicolumn{6}{c}{\textbf{I2I Retrieval Traffic}} & \multicolumn{6}{c}{\textbf{Overall Recommendation}} \\
                \cmidrule(lr){2-7} \cmidrule(lr){8-13}
                & \textit{Watch Time} $\uparrow$ & \textit{Like} $\uparrow$ & \textit{Follow} $\uparrow$ & \textit{Reshare} $\uparrow$ & \textit{Complete Watch} $\uparrow$ & \textit{Skip} $\downarrow$ & \textit{Watch Time} $\uparrow$ & \textit{Like} $\uparrow$ & \textit{Follow} $\uparrow$ & \textit{Reshare} $\uparrow$ & \textit{Complete Watch} $\uparrow$ & \textit{Skip} $\downarrow$ \\
                \midrule
                07/16 & $47.8\%$ & $4.2\%$ & $23.1\%$ & $28.4\%$ & $108.9\%$ & $-15.2\%$ & $3.0\%$ & $2.2\%$ & $1.7\%$ & $3.9\%$ & $7.7\%$ & $-2.2\%$ \\
                07/17 & $31.6\%$ & $10.0\%$ & $13.2\%$ & $32.9\%$ & $86.4\%$ & $-13.9\%$ & $3.5\%$ & $2.1\%$ & $2.3\%$ & $4.2\%$ & $9.1\%$ & $-2.5\%$ \\
                07/18 & $20.3\%$ & $8.5\%$ & $9.4\%$ & $32.7\%$ & $74.4\%$ & $-13.6\%$ & $3.4\%$ & $2.5\%$ & $2.0\%$ & $3.8\%$ & $8.5\%$ & $-2.3\%$ \\
                07/19 & $19.0\%$ & $1.7\%$ & $-8.4\%$ & $13.9\%$ & $41.6\%$ & $-9.2\%$ & $3.5\%$ & $2.1\%$ & $1.3\%$ & $5.1\%$ & $8.8\%$ & $-2.6\%$ \\
                07/20 & $36.6\%$ & $26.1\%$ & $9.6\%$ & $31.2\%$ & $115.8\%$ & $-16.0\%$ & $3.0\%$ & $3.6\%$ & $3.3\%$ & $4.4\%$ & $9.2\%$ & $-2.5\%$ \\
                07/21 & $33.9\%$ & $12.1\%$ & $13.2\%$ & $23.3\%$ & $82.5\%$ & $-16.3\%$ & $4.4\%$ & $2.9\%$ & $2.1\%$ & $4.9\%$ & $11.4\%$ & $-2.7\%$ \\
                \midrule
                Avg. & $31.5\%$ & $10.4\%$ & $10.2\%$ & $27.1\%$ & $85.0\%$ & $-14.1\%$ & $3.6\%$ & $2.5\%$ & $2.2\%$ & $4.4\%$ & $9.1\%$ & $-2.5\%$ \\
                \bottomrule
            \end{tabular}
            \vspace{1ex}
            \caption{Online A/B testing results. Metrics are reported on the evaluated I2I retrieval traffic and the overall recommendation traffic, respectively.}
            \label{tab:online}
            \vspace{-1ex}
        \end{table*}

    \subsection{Implementation Details}
        All embedding models use Qwen3-VL-2B-Instruct \cite{bai2025qwen3} as the backbone.
        Each video input contains $4$ uniformly sampled frames and associated textual metadata, including caption, OCR, and ASR transcript.
        The maximum input length is set to $2{,}048$ tokens per video, and the maximum video pixel budget is set to $2.36$ million pixels.
        We fine-tune the model with LoRA \cite{hu2022lora} using rank $128$, and train with bf16 precision and FSDP2.
        
        For the primary task, the embedding model is trained with a per-device batch size of $64$.
        The contrastive learning temperature is set to $0.02$, and cross-GPU all-gather is applied to increase the number of in-batch negatives.
        For Matryoshka representation learning, we use embedding dimensions $\{128,256,512,1{,}024,2{,}048\}$ with uniform loss weights.
        
        For the auxiliary reasoning task, Qwen3-VL-8B-Instruct \cite{bai2025qwen3} is used as the teacher model to generate reasoning supervision.
        The teacher model generates reasoning traces from $20$ million balanced video pairs.
        The student model is trained on approximately $12$ million generated reasoning samples using supervised fine-tuning.
        The SFT training runs for one epoch with a global batch size of $2{,}048$.
        We use AdamW with learning rate $4\times10^{-4}$ and cosine learning rate schedule with warmup.
        The LoRA configuration for SFT uses rank $128$, alpha $128$, dropout $0.0$, and no bias parameters.
        
        Starting from the SFT checkpoint, we further perform GRPO reinforcement learning.
        During RL training, each prompt is sampled with group size $8$.
        The rollout uses temperature $1.0$, top-p $0.95$ sampling, and a maximum response length of $512$ tokens.
        The GRPO optimization uses a KL constraint with coefficient $0.01$ against the SFT reference model.

    \subsection{Baseline Methods}
        We compare the proposed method with three representative baselines.
        \textbf{U2I Item Tower} is the real I2I embedding model used in the recommender systems.
        It generates item embeddings using the item tower of a user-to-item (U2I) dual-encoder retrieval model and serves as the real baseline in both offline and online evaluations.
        \textbf{Qwen3-VL-8B} \cite{bai2025qwen3} directly uses the pretrained Qwen3-VL-8B-Instruct model as the embedding encoder without any task-specific fine-tuning.
        Video embeddings are extracted using the same inference pipeline as our method.
        \textbf{Qwen3-VL-Embedding-2B} \cite{li2026qwen3} directly uses the pretrained Qwen3-VL-Embedding-2B model, which is optimized for general multimodal embedding tasks, without further fine-tuning on our co-engagement data.
        
        Unless otherwise specified, all methods are evaluated using the same datasets, retrieval protocol, and evaluation metrics, and all models use 128-dimensional embeddings for a fair comparison.

    \subsection{Main Results}
        \subsubsection{Offline Evaluation}
        Table \ref{tab:offline} summarizes the offline evaluation results on the three evaluation sets.
        Overall, SCENE-RL consistently achieves the best performance across all metrics.
        
        Compared with the U2I item tower, SCENE-RL improves retrieval quality on all three evaluation sets.
        On the in-distribution eval set, it achieves lower InfoNCE loss together with higher Hit@1 and Hit@50.
        On the binary classification eval set, it also obtains higher ROC-AUC and F1, indicating stronger capability in distinguishing co-engaged and non-co-engaged video pairs.
        Most importantly, on the online simulation eval set, SCENE-RL substantially improves R@P70 ($0.010 \rightarrow 0.075$) and R@P80 ($0.005 \rightarrow 0.037$), demonstrating significantly better generalization to future cold-start content.
        
        Compared with two off-the-shelf multimodal foundation models without recommendation-specific fine-tuning, both Qwen3-VL-8B and Qwen3-VL-Embedding-2B perform substantially worse than SCENE-RL.
        This highlights the importance of explicitly modeling user co-engagement behavior rather than relying solely on generic multimodal representations.

        \subsubsection{Online Evaluation}
        We evaluate the proposed model through an online A/B experiment.
        The treatment arm replaces the existing I2I retrieval embedding model with our proposed model, while all other retrieval sources, ranking models, and serving configurations remain unchanged.
        The control arm continues to use the existing system.
        
        Table \ref{tab:online} reports two groups of metrics.
        \textbf{I2I retrieval traffic} is computed only on recommendation impressions generated by the evaluated I2I retrieval service, directly measuring the quality of the learned item embeddings.
        \textbf{Overall recommendation} traffic is computed over all recommendation impressions and reflects the end-to-end impact on the entire recommendation system.
        
        As shown in Table \ref{tab:online}, our method consistently outperforms the real baseline throughout the six-day experiment.
        On I2I retrieval traffic, for example, it improves watch time by $31.5\%$ and complete watches by $85.0\%$.
        More importantly, replacing only the I2I embedding model also leads to consistent improvements in overall recommendation quality, including $3.6\%$, $2.5\%$, $2.2\%$, $4.4\%$, $9.1\%$ increase in watch time, and $2.5\%$ reduction in skip rate, respectively.
        The $95\%$ confidence intervals for the improvements are $0.10\%$, $0.17\%$,  $0.90\%$,  $0.48\%$,  $0.14\%$,  $0.05\%$, respectively.
        This demonstrate the effectiveness of the proposed method in a real recommendation system.

        \begin{table}[t]
            \centering
            \small
            \setlength{\tabcolsep}{3pt}
            \renewcommand{\arraystretch}{1.15}
            \begin{tabular}{lccc}
                \toprule
                \textbf{Model} & \textbf{CoT (by MLLM)} & \textbf{CoT (by human)} & \textbf{Final pred.} \\
                \midrule
                Teacher & $\bf{0.62}$ & $0.73$ & - \\
                Distilled Reasoner & $0.44$ & $0.71$ & $0.66$ \\
                RL Reasoner & $0.31$ & $\bf{0.78}$ & $\bf{0.76}$ \\
                \bottomrule
            \end{tabular}
            \vspace{1ex}
            \caption{Reasoning-trace quality (accuracy). \textit{CoT (by MLLM/ human)}: fraction of rationales judged well-grounded by a MLLM judge/human raters. \textit{Final pred.}: co-engagement prediction accuracy. Teacher is label-conditioned, so it is not a comparable predictor.}
            \label{tab:reasoning_quality}
            \vspace{-1ex}
        \end{table}

        \subsubsection{Quality of Generated Reasoning Traces}
        We study the quality of the generated reasoning on $300$ co-engagement cases, judged both by an automatic MLLM judge (Qwen3-VL-32B) and by three human raters through majority voting (Table \ref{tab:reasoning_quality}).
        In terms of prediction accuracy, the RL reasoner beats the distilled reasoner ($76\%$ vs. $66\%$). The teacher is told the ground-truth label before generating its reasoning, so it is not a comparable predictor.

        The two reasoning-quality judges disagree: the MLLM judge ranks Teacher $>$ Distillation $>$ RL, but the human raters rank RL $>$ Teacher $>$ Distillation.
        The reason is that the MLLM judge decides whether a reason is well-grounded mainly by how similar the two videos' content is.
        When RL correctly explains that two videos are co-engaged for a non-content reason, such as a shared audience, the MLLM judge sees little content overlap and wrongly marks the reason as made up.
        Human raters understand this behavioral logic and rate RL highest, so we trust the human scores more.

        For negative pairs, Teacher tends to fall back on a fixed template, whereas Distilled and RL reasoners actually reason about who each video's audience is.
        RL most often fixes the vague, over-broad reasons the distilled model invents, though it still produces such reasons occasionally.
        Representative examples are provided in case study (Section \ref{sec:case_study}).

    \subsection{Ablation Study}
    \label{sec:ablation}
        We evaluate the contribution of the auxiliary reasoning task using four ablation variants.
        \textbf{SCENE-CL-only} trains the model with contrastive learning only, \textbf{SCENE-distillation} introduces reasoning supervision through knowledge distillation, \textbf{SCENE-RL-label-only} predicts only the label during reasoning without generating an explanation, and \textbf{SCENE-RL-semantic-only} outputs generic semantic reasoning rather than co-engagement reasoning.
        
        As shown in Table \ref{tab:offline}, adding reasoning supervision (SCENE-distillation vs. SCENE-CL-only) consistently improves over contrastive learning alone across all three evaluation sets.
        Further applying reinforcement learning (SCENE-RL vs. SCENE-distillation) brings additional improvement on nearly every metric.
        In addition, both SCENE-RL-label-only and SCENE-RL-semantic-only perform worse than SCENE-RL, demonstrating that co-engagement-based reasoning is important for improving the quality of the embeddings generated by the model.

    \subsection{Case Study}
    \label{sec:case_study}
\begin{figure}[t]
        \begin{subfigure}{0.15\textwidth}
            \centering
            \includegraphics[width=\linewidth]{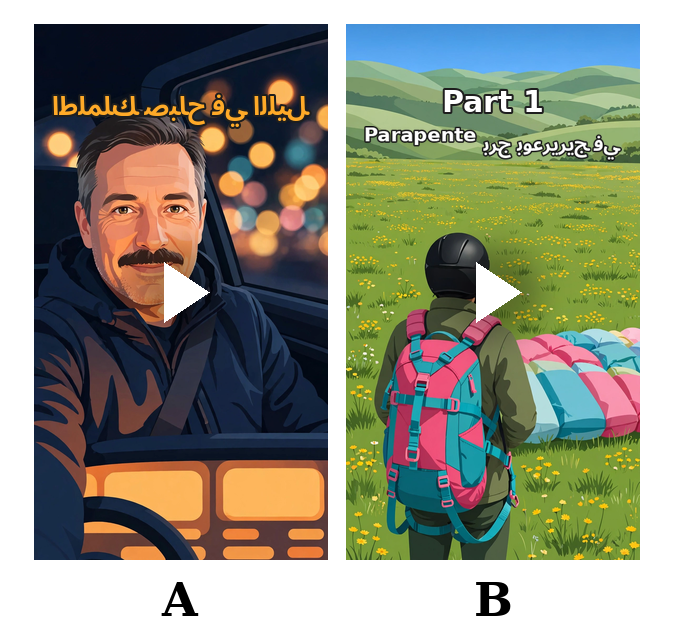}
            \caption{Video pair 1}
            \label{fig:case1}
        \end{subfigure}
        \hfill
        \begin{subfigure}{0.15\textwidth}
            \centering
            \includegraphics[width=\linewidth]{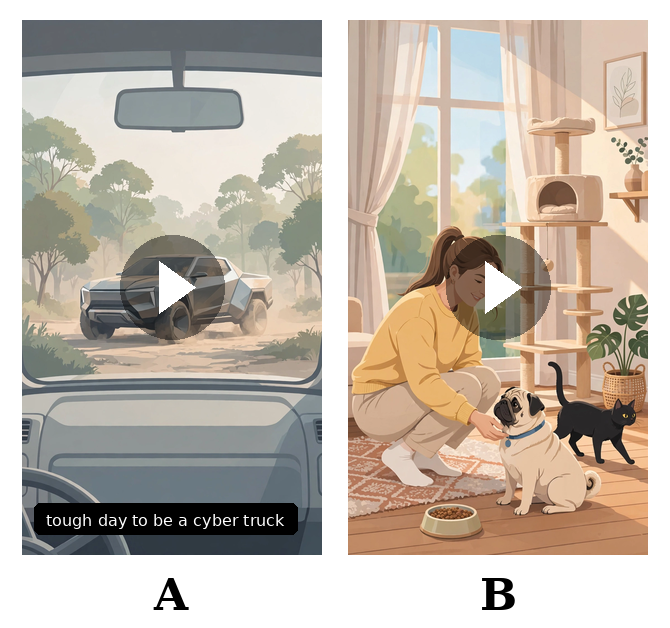}
            \caption{Video pair 2}
            \label{fig:case2}
        \end{subfigure}
        \hfill
        \begin{subfigure}{0.15\textwidth}
            \centering
            \includegraphics[width=\linewidth]{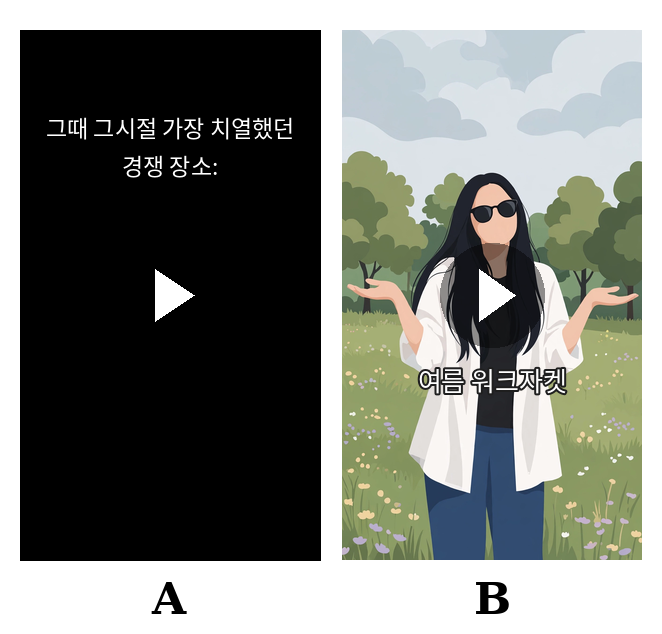}
            \caption{Video pair 3}
            \label{fig:case3}
        \end{subfigure}
        \caption{Three co-engaged video pairs of increasing difficulty in our case study: (a) distillation relates a content-dissimilar pair a non-reasoning model misses; (b) RL relates a subtler similar-creator pair distillation dismisses; (c) RL fabricates a shared creator and fails.}
        \label{fig:case_study}
        \vspace{-1ex}
    \end{figure}

        We examine three co-engagement pairs of increasing difficulty (Figure \ref{fig:case_study}), which share one mechanism: reasoning bridges videos of different content through a shared creator, audience, or community.
        The full generated reasoning traces for all three examples are provided in Appendix \ref{app:reasoning}.

        \textbf{Example 1 (Distillation \textcolor{mygreen}{succeeds})}.
        An Algerian in-car comedy skit (A) and a paragliding clip (B) look entirely unrelated, so a non-reasoning model judges them not co-engaged (wrong).
        The distilled reasoner recognizes the same Algerian creator and audience and correctly predicts co-engagement.
        
        \textbf{Example 2 (RL \textcolor{mygreen}{succeeds} where distillation \textcolor{myred}{fails})}.
        A ``cars'' vlog (A) and a pet vlog (B) from similar creators.
        The distilled reasoner dismisses them as ``different topics, broad overlap'' and predicts not co-engaged (wrong); The RL reasoner identifies the similar creators whose audience follows them across topics, and predicts correctly. RL's improvement concentrate on such harder cases, where it commits to a concrete shared anchor instead of retreating to a vague ``broad audience''.
        
        \textbf{Example 3 (RL \textcolor{myred}{fails})}.
        A Korean gaming clip (A) and an outdoor-fashion clip (B) featuring different people form a popularity-matched negative.
        RL fabricates a nonexistent ``same woman appears in both'' to force a same-creator bridge and predicts co-engaged (wrong). This is the dark side of Example 2's behavior: when no anchor exists, RL invents one, and our audit shows most of its unsupported rationales are such fabrications.
        This could be mitigated by a \emph{grounding-aware} reward: an MLLM judge checks each concrete anchor in the rationale (e.g., ``same creator'') against the sampled frames, and a trajectory is rewarded only when its asserted anchors are visually supported, so a fabricated bridge is penalized even when it happens to yield the correct label.
        In practice, this signal can be added as an auxiliary reward during GRPO, or used offline to filter fabricated trajectories before training.

\section{Conclusion and Future Work}
    We presented SCENE, a multi-task framework for learning semantic and co-engagement aware item embeddings for I2I recommendation.
    Built on a shared MLLM backbone, it couples contrastive embedding learning with an auxiliary task that reasons about why two videos are co-engaged, via both knowledge distillation and reinforcement learning.
    This reasoning is applied only during training, injecting behavioral knowledge into the encoder at no additional inference computation overhead.
    Offline and online experiments confirm substantial improvement over baseline methods, especially on cold-start content.

    We see several directions for future work.
    First, as our case study shows, the RL reasoner can fabricate unsupported anchors; a grounding-aware reward that verifies each asserted anchor against the video frames could improve reasoning faithfulness and further sharpen the embeddings.
    Second, our supervision is currently derived from pairwise co-engagement; incorporating richer behavioral signals, such as session-level or sequential co-engagement and social or temporal context, may capture collaborative structure that pairwise statistics miss.
    Third, the reasoning-augmented embedding paradigm is general, and we plan to extend it beyond I2I retrieval to other retrieval sources and to ranking, as well as to additional surfaces and modalities.

\bibliographystyle{ACM-Reference-Format}
\balance
\bibliography{reference}

\appendix
\newpage
%\onecolumn

\section{Prompt Details}
    \label{app:prompt}
    This section presents the prompts used for constructing and training the auxiliary reasoning model.
    
    \subsection{Teacher Reasoning Generation Prompt}
    \label{app:prompt_teacher}
        We use a stronger multimodal large language model as the teacher model to generate reasoning traces for supervised fine-tuning.
        The teacher is provided with the ground-truth co-engagement label obtained from user interaction data and is instructed to analyze the behavioral relationship between two videos.
        
        \begin{lstlisting}
You are analyzing two short videos, Video A and Video B. You are TOLD the ground truth from real user behavior data: whether the same users co-engage both (watch and engage with both more than chance) - YES or NO.
            
This behavioral fact is NOT visible in the videos themselves; trust it completely. Your job is pure ANALYSIS of that fact, not to re-decide it: if the two ARE co-engaged, work out WHY the same users watch and engage with both; if they are NOT, work out WHY the two videos have no plausible common viewer.
            
First say what each video actually is, then reason it through, and only at the end state the conclusion, which simply restates the given answer.
            
When the answer is YES, a real reason exists even if the two videos are about DIFFERENT subjects. The same users often co-engage across topics because of a shared audience, language, region, community, fandom, creator scene, mood, aesthetic, or broad personal taste. Look for that reason rather than assuming a shared subject.
            
When the answer is NO, explain what makes their subjects and audiences genuinely disjoint.
            
Describe each video only from its own content, and never invent a shared subject that is not really there.
            
Video A:
<|vision_start|><|video_pad|><|vision_end|>
            
Video A text:
{video_a_text}
            
Video B:
<|vision_start|><|video_pad|><|vision_end|>
            
Video B text:
{video_b_text}
            
GROUND TRUTH:
{label}
            
Answer as exactly four separate lines, each on its own line and starting with the label:
            
Video A:
one factual sentence describing what A shows.
            
Video B:
one factual sentence describing what B shows.
            
Why co-engaged:
two to four sentences of analysis explaining why the same users watch and engage with both videos.
            
Conclusion:
a single sentence that restates the given answer and begins with either "So, yes," or "So, no," so the verdict is machine-extractable.
        \end{lstlisting}

    \subsection{Reasoning Model Training Prompt}
    \label{app:prompt_sft}
        The auxiliary reasoning model is trained using the following prompt format.
        Unlike the teacher generation prompt, the training prompt does not expose the ground-truth label.
        The model learns to infer the co-engagement relationship from multimodal video information and generate the corresponding reasoning sequence.
        
        \begin{lstlisting}
You are shown two short videos, Video A and Video B, along with their caption, on-screen text, and transcript. Decide whether the SAME group of users co-engage with (watch and engage with) both.
        
The same users often co-engage across DIFFERENT subjects because of a shared audience, language, region, community, fandom, creator scene, mood, aesthetic, or broad overlapping taste, so a genuine connection can exist even when the two videos are about different topics; look for that rather than assuming a shared subject.
        
Video A:
<|vision_start|><|video_pad|><|video_pad|> ... video A visual tokens ...<|video_pad|><|vision_end|>
        
Video A text:
{video_a_text}
        
Video B:
<|vision_start|><|video_pad|><|video_pad|> ... video B visual tokens ... <|video_pad|><|vision_end|>
        
Video B text:
{video_b_text}
        
Describe each video only from its own content -- never attribute one video's content to the other, and do not invent anything not actually shown.
        
Answer as exactly four lines, each starting with its label:
        
Video A:
one factual sentence describing what A shows.
        
Video B:
one factual sentence describing what B shows.
        
Why co-engaged:
two to four sentences of analysis explaining why the same users co-engage with both videos. If the videos are co-engaged, identify the most specific true connection, such as shared audience, language, region, community, creator style, format, mood, aesthetic, or broad overlapping taste.
        
Conclusion:
a single sentence beginning with "So, yes," if the same users co-engage both videos, or "So, no," if they do not.
        \end{lstlisting}

\section{Generated Reasoning Traces in The Case Study}
\label{app:reasoning}
    We provide the reasoning traces underlying the three case-study examples in
    Section~\ref{sec:case_study}.
    Each trace follows the model's output format
    (\textit{Video A} / \textit{Video B} / \textit{Why co-engaged} / \textit{Conclusion}).

    \subsection{Example 1: Distillation succeeds where a non-reasoning model fails}
        \textbf{No-reasoning baseline (\textcolor{myred}{incorrect}, predicts not co-engaged)}
        
        Without a rationale, the model scores the pair by content alone; the two clips
        share almost no visual content, so it assigns low similarity and predicts
        \textit{not} co-engaged.
        \vspace{1ex}
    
        \noindent\textbf{Distilled reasoner (\textcolor{mygreen}{correct}, predicts co-engaged)}
        
        \texttt{Video A: An in-car, selfie-style comedy skit; the creator talks to the camera with Arabic on-screen captions, joking about an everyday situation.
        Video B: An outdoor paragliding (``Parapente'') clip with Arabic captions, showing the creator gearing up and launching from a hillside.
        Why co-engaged: The two videos cover very different subjects---to-camera comedy versus an extreme outdoor sport---but both are in Arabic and appear to come from the same Algerian creator in the same personal style.
        This creator's followers are drawn by the creator and a shared regional/community identity rather than by a single topic, so they tend to watch both.
        Conclusion: So, yes, the two videos are likely to be co-engaged.}

    \subsection{Example 2: RL succeeds where distillation fails}
        \textbf{Distilled reasoner (\textcolor{myred}{incorrect}, predicts not co-engaged).}
        
        \texttt{Video A: A vlog filmed from inside a car, commenting on a vehicle.
        Video B: An indoor vlog about a pet, showing the person with a cat.
        Why co-engaged: One video is about cars and the other about pets;
        these are unrelated topics with only broad, general lifestyle appeal, and no specific shared subject links them.
        Conclusion: So, no, they are unlikely to be co-engaged.}
        \vspace{1ex}
    
        \noindent\textbf{RL reasoner (\textcolor{mygreen}{correct}, predicts co-engaged).}
        
        \texttt{Video A: A casual personal vlog in a car, talking to the camera.
        Video B: A casual personal vlog at home with a pet, in the same to-camera style.
        Why co-engaged: Although the topics differ, both are personal vlogs from similar creators with a consistent tone and presentation.
        These creators' audience follows them for their personality and style rather than any single topic, so viewers of one are likely to watch the other.
        Conclusion: So, yes, the two videos are likely to be co-engaged.}

    \subsection{Example 3: RL fabricates a shared anchor}
        \textbf{RL reasoner (\textcolor{myred}{incorrect}, predicts co-engaged).}
        
        \texttt{Video A: A short clip with a dark screen and Korean text referencing a nostalgic, competitive gaming memory.
        Video B: An outdoor clip of a woman in a summer outfit, with Korean text about fashion.
        Why co-engaged: The same woman appears in both videos, so they are from the same creator, and her followers would watch both despite the different topics.
        Conclusion: So, yes, the two videos are likely to be co-engaged.}

\end{document}